# Neuron Order Can Create Apparent Topology Effects in Lempel–Ziv Perturbational Complexity

Farbod Bigdeli[a,*], Ishfaq Ahmad[a]

[a] Department of Computer Science and Engineering, The University of Texas at Arlington, Box 19015, Arlington, TX 76019-0015, USA

* Corresponding author. E-mail addresses: fxb7343@mavs.uta.edu (F. Bigdeli), iahmad@cse.uta.edu (I. Ahmad).

## Abstract

**Background:** The Lempel–Ziv (LZ) complexity of binarized multichannel activity is widely used to compare brain states. It is also the core step of the original Perturbational Complexity Index (PCI). Because LZ parses a one-dimensional sequence, the neuron-by-time matrix must be flattened; consequently, the results may depend on row order. Yet channel and neuron numbers often follow how data were recorded or created. This raises the question of whether row order can create apparent effects of network structure, and whether PCI’s activity sorting prevents them.

**New method:** We studied row order in 2,420 simulated spiking networks with known, independently varied structure and numbering. Our pipeline uses a standard LZ76 parse and scores each response against surrogate responses ($PCI_z$). Additionally, we used two published implementations that use the original PCI parse. Across the three implementations, we compared rows ordered by neuron number with randomly relabeled rows, with and without activity sorting, and checked whether the results agreed.

**Results:** With rows ordered by neuron number, Watts–Strogatz (WS) networks showed significantly lower $PCI_z$ than Erdős–Rényi, stochastic block model, and Hybrid networks at almost every size. In WS networks, rewiring additional edges increased the complexity. However, with randomly numbered neurons, neither the WS deficit nor the rewiring trend remained significant in $PCI_z$ at any size, while paired tests showed that row order changed both at every size.

**Comparison with existing methods:** Activity sorting did not remove these effects.

**Conclusions:** Studies should report the row order and tie rule and check key comparisons under random relabeling.

## 1. Introduction

Lempel–Ziv (LZ) complexity [1] underpins the Perturbational Complexity Index (PCI) [2]. PCI distinguishes conscious from unconscious conditions in a large benchmark population [3]. LZ measures of spontaneous activity vary with conscious state [4,5]. Applied to multichannel neural activity, LZ quantifies how differentiated that activity is [4], and measures how compressible a sequence is. Beyond human recordings, researchers have computed perturbational complexity in whole-brain models [6,7] and in vitro cultures [8]. In a study of transcranial magnetic stimulation (TMS) responses during wakefulness and sleep, models with recurrent interactions between cortical regions better accounted for the more complex waking responses [9].

The core step in the calculation of PCI is the LZ compression of the binarized cortical response to TMS. Widespread, differentiated responses are harder to compress and tend to yield higher PCI values than stereotyped or spatially restricted responses. Most applications compare complexity between conditions, groups or models. A bias in the computation that differs between the conditions can therefore be mistaken for a real difference. One step of the computation enables such a bias. Multichannel LZ-based measures, including PCI, operate on binary matrices whose rows are channels, cortical sources or neurons and whose columns are time bins. Because LZ parses a one-dimensional sequence, the matrix must first be flattened, usually by reading one time bin at a time and taking the rows in turn within each bin [2,5]. The result then depends on the order of the rows, as Zozor et al. [10] showed with two interleaved sequences. The dependence matters most when the numbering itself carries structure, and in practice it often does.

Channel and neuron numbers tend to follow how the data were recorded or created. Electroencephalography (EEG) montages and electrode arrays list channels by position, and probe channels, sorted units and reconstructed sources are often ordered by depth or anatomical region. Network generators similarly assign numbers to nodes by position or module. In a ring lattice [11], for example, neurons with adjacent indices are connected. If connected neurons tend to fire together, reading the rows in index order places similar activity patterns next to each other and can make the sequence easier to compress. Two systems whose numbering carries structure to different degrees could then differ in measured complexity because of how they are read, not how they behave.

Preventing such differences is hardly straightforward. Casali et al. [2] proposed minimizing LZ complexity over all row orders. Because an exhaustive search is impractical for large matrices, the original PCI approximates this minimum by activity sorting, ordering sources by their number of significant samples. In sparse responses, however, many rows share the same total activity. Since silent rows are identical, their order does not matter. Active rows with the same total but different time patterns are also common, and their order is left to the sorting routine, which may keep the original numbering. Order-invariant alternatives, such as the joint LZ complexity of Zozor et al. [10], treat each time point as one symbol. Thus, a short response leaves only a few symbols to parse.

Previous work has addressed only parts of this problem. For example, Casali et al. [2] did not state how tied sources are ordered. The multichannel LZ measure of Schartner et al. [5] reads EEG channels in their given order, and two modeling studies describe flattening the binarized matrix without specifying the order in which nodes are read [6,7]. Yet the result depends on that order. This raises the question of whether row order can create apparent effects of network structure, and whether PCI’s activity sorting prevents them. In other words, does numbering that follows network structure lead to apparent differences between networks, and can activity sorting prevent such differences?

We sought answers to these questions in simulated spiking networks, where both the network structure and the neuron numbering are known and can be changed independently. We read the same responses under different row orders, in our own pipeline and in two published implementations of PCI’s LZ step. A synthetic benchmark with known structure complements these comparisons by examining what each row order detects. Our testing framework also provides a practical check, with code, for assessing how sensitive an LZ comparison is to row order and tie-breaking. We also apply this check to public recordings of mouse cortical responses to electrical stimulation, comparing wakefulness with isoflurane anesthesia. More broadly, the work treats the row order and the tie-breaking rule as part of the definition of an LZ measure, which should be reported with any result. The study focuses on PCI-like measures in simulated data; it does not assess clinical PCI or test a theory of consciousness.

The rest of the paper is organized as follows: Section 2 describes the simulated networks, the complexity measures, the row orders, the analyses and the application to recorded responses. Section 3 presents the results. Section 4 provides detailed observations, limitations and conclusions.

## 2. Materials and Methods

### 2.1. Network Topologies

We created directed networks from five topology families: Erdős–Rényi (ER), Watts–Strogatz (WS), Barabási–Albert (BA), stochastic block model (SBM) and a Hybrid modular topology. All targeted a mean out-degree $\mathrm{k}_{\mathrm{out}} = 2$ (about $2N$ directed edges). Thus, the number of directed edges was approximately matched across families. The primary comparison used eight sizes ($N$ = 100, 200, 500, 1000, 1500, 2000, 2500 and 3000) with 20 realizations per family and size (800 networks). Within a size and seed, all families shared the perturbation targets and inhibitory neurons, so we compared families within seeds. We excluded self-connections.

ER networks [12,13] included each ordered pair independently with probability $2/(N - 1)$. WS networks [11] were directed ring lattices in which node $i$ projected to nodes $i + 1$ and $i + 2$ (mod N); we then rewired each edge with probability p to a uniformly drawn new target, keeping the edge count at $2N$ (primary comparison: $\mathrm{p} = 0.1$). We grew BA networks [14] by preferential attachment with $m = 1$, each attachment forming a reciprocal pair of directed edges, so the underlying undirected graph is a tree: $2(\mathrm{N} - 1)$ directed edges connect only $N - 1$ distinct neuron pairs, whereas the other families connect about $2N$. SBM networks [15] had $M = 4$ modules of $\mathrm{n}_{\mathrm{m}} = N/M$ neurons, and we connected each ordered pair with probability $\mathrm{p}_{\mathrm{within}}$ or $\mathrm{p}_{\mathrm{between}}$, set so that 80% of the expected edge budget $\mathrm{E}_{\mathrm{target}} = \mathrm{N} \cdot \mathrm{k}_{\mathrm{out}}$ fell within modules:

$$p_{\text{within}} = \frac{0.8E_{\text{target}}}{Mn_m(n_m-1)} \tag{1}$$

and

$$p_{\text{between}} = \frac{0.2E_{\text{target}}}{N(N-n_m)}. \tag{2}$$

Hybrid networks had the same modules and within-module edges, plus a fixed budget of $\lfloor 0.2 \cdot E_{target} \rfloor$ inter-module edges. We placed a fraction $1 - \alpha$ of these uniformly and the rest preferentially, with probability proportional to a neuron’s current inter-module degree plus one, so increasing $\alpha$ concentrates the inter-module edges on fewer neurons without changing their number (primary comparison: $\alpha = 0.25$).

## 2.2. Neuron Model, Calibration and Perturbation

Neurons were leaky integrate-and-fire units simulated in Brian 2 [16], in which the membrane potential $v_i$ of neuron i followed

$$\tau_m \frac{dv_i}{dt} = -(v_i - E_L). \tag{3}$$

Here $\tau_m$ is the membrane time constant and $E_L$ the resting potential. When $v_i$ reached threshold, the neuron spiked and $v_i$ was reset, followed by a refractory period (values in Table 1). Twenty percent of neurons were inhibitory, and a presynaptic spike changed the postsynaptic potential by a fixed excitatory or inhibitory weight after a 1 ms delay. Each neuron received independent background excitation from 45 Poisson inputs at 100 Hz throughout the run.

Table 1. Model and simulation parameters

| Parameter | Value |
| --- | ---: |
| Resting membrane potential $E_L$ | −70 mV |
| Firing threshold $V_{th}$ | −50 mV |
| Reset potential $V_{reset}$ | −65 mV |
| Membrane time constant $\tau_m$ | 20 ms |
| Refractory period | 2 ms |
| Simulation time step | 0.1 ms |
| Excitatory recurrent weight | +2.75 mV |
| Inhibitory recurrent weight | −6.0 mV |
| Synaptic delay | 1 ms |
| Inhibitory neuron fraction | 20% |
| Background Poisson inputs per neuron | 45 |
| Background input rate | 100 Hz |
| Baseline duration | 500 ms |
| Perturbation magnitude | 80 mV |
| Perturbed neuron fraction | 10% |
| Post-perturbation analysis window | 100 ms |

| Parameter | Value |
| --- | --- |
| Analysis bin width | 5 ms |
| Temporal bins per response | $T = 20$ |

We calibrated the background-input weight for each family and size on one realization and then used it for all 20 seeds (0.185–0.194 mV; Table S1). We accepted a weight when, over the full 500 ms baseline including the start of the simulation, the mean firing rate was 3–7 Hz and the mean coefficient of variation (CV) of interspike intervals, over neurons with at least three spikes, was at least 0.25. We chose these as the operational criteria for this study. They do not establish an asynchronous irregular state, which also requires the absence of population synchrony [17]. We call realizations that met both criteria in regime; we kept those outside them and examined them in sensitivity analyses. ER and SBM used 0.192 mV at every size, Hybrid used 0.192 mV except at $N = 100$ (0.194 mV), WS used 0.192 mV except at $N = 1500$ and 3000 (0.190 mV), and BA used 0.192 mV at $N = 100$ and lower weights at $N \geq 200$ (0.185–0.190 mV). The comparisons therefore test topology under a family-specific calibration, not under a single background weight. We did not tune any calibration parameter with respect to $PCI_z$.

At 500 ms, we instantaneously raised the membrane potential of a randomly chosen 10% of neurons by 80 mV, bringing every target above threshold, and recorded the response for 100 ms. We chose targets once per seed and shared them across all families, and we kept the perturbation parameters the same in every condition. Simulations used Brian 2 (version 2.9.0) in Python 3.14.0, with random seeds 101–120 for the 20 realizations per condition; analyses used NumPy 2.3.3 [18], SciPy 1.16.2 [19] and pandas 3.0.6 [20].

### 2.3. Spike Binning and Binarization

We binned spike times into a response matrix covering the 100 ms after the perturbation in 5 ms bins ($T = 20$, half-open bins starting at the perturbation) and a baseline matrix covering the preceding 500 ms in the same bins, each with one row per neuron, including perturbed and silent ones. By default, Brian 2 tests thresholds before it delivers synaptic input within a time step [16], so the earliest spike the perturbation can cause falls in the first response bin. We set a response bin to 1 if the neuron’s count exceeded its mean count per baseline bin, which for any neuron with a mean baseline rate below 200 Hz means at least one spike. Response density $d$ was the fraction of ones. Because each threshold depends only on the neuron’s own counts, binarization does not depend on row order, and we applied all row orders to the binary matrix.

### 2.4. Perturbational Complexity Computation

We flattened the binary matrix time bin by time bin, as in multichannel LZ measures of EEG [5], reading the rows in their current order within each bin. This is the only step at which neuron order enters the measures. The original PCI also reads the matrix time bin by time bin, but its parse does not let a phrase continue into the next bin [2, Supplementary Materials]. The two phrase counts therefore differ, although both depend on row order (Supplementary Note S1). The published implementations tested below use the original parse. We computed the phrase count $c_{LZ76}$ with an exhaustive-history LZ76 parse [1,21], checked against a reference implementation (Supplementary Methods), and normalized it by the sequence length $n = NT$:

$$c_{\text{obs}} = c_{\text{LZ76}} \frac{\log_2 n}{n}. \tag{4}$$

$PCI_z$ compares $c_{obs}$ with a null of 100 surrogates (random seed 123) of two alternating types. The 50 column permutations shuffle the T time bins and keep the pattern within each bin. The 50 row shifts circularly shift each neuron’s sequence by an independent random offset of 1 to $T - 1$ bins and keep each neuron’s total. Both types keep every neuron in its own row, so we generated the surrogates from the matrix in the order we analyzed. With $\mu_{null}$ and $\sigma_{null}$ the mean and sample standard deviation (SD) of the 100 surrogate values,

$$PCI_z = \frac{c_{\text{obs}} - \mu_{\text{null}}}{\sigma_{\text{null}}}. \tag{5}$$

We set $PCI_z$ to zero if $\sigma_{null} < 10^{-12}$. Its sign is relative to the surrogate model, not an absolute boundary between complex and non-complex responses. Following the source-entropy normalization of the original PCI [2], we also computed

$$c_{ent} = \frac{c_{obs}}{H_2(d)}, \quad H_2(d) = -d \log_2 d - (1 - d) \log_2(1 - d), \tag{6}$$

where d is the response density. Because d does not depend on row order, reordering changes $c_{ent}$ in proportion to $c_{obs}$. $PCI_z$ was the pre-specified primary measure; $c_{obs}$ and $c_{ent}$ were robustness measures.

### 2.5. Row Orders

We analyzed each binary response matrix under the row orders in Table 2 (Fig. 1), which differ only in how the same response is read. Two orders, idx and sidx, depend on the neuron labels (label-dependent orders). The other four are label-free: eg1 and eg2 are exactly invariant to relabeling, because rows with the same total and the same time pattern are identical, whereas rel and srnd are invariant in distribution, so we averaged them over a finite number of draws. In the primary networks and the WS sweep, we averaged rel and srnd over 200 draws per network, after extension from 20 draws under the precision rule (see Section 2.13); Section 2.12 gives the draw counts for the other data sets. Fig. 1 illustrates the mechanism with a small illustrative matrix in which neurons with adjacent indices fire together (neurons 1–2 in bin 1, 3–4 in bin 2, and 5, 7 and 9 in bins 3, 4 and 5). Its LZ76 parse gives 5 phrases in index order, 10 after a random relabeling, and 6 or 9 after activity sorting with ties in index or random order. Sorting separates silent from active rows but leaves the order within each group to the tie rule. The example shows the mechanism, not the size of the effect.

Table 2. Row orders.

| Code | Row order | Purpose |
| --- | --- | --- |
| idx | Neuron index | The order used in our original topology analyses (Section 2.12) |
| rel | Random relabeling. Draw k for size N and seed s is numpy.random.default_rng([20261009, N, s, k]).permutation(N). The same permutation is used for every family and sweep level at a given N, s and k, so comparisons stay paired | Breaks the link between neuron index and network structure on average; averaged over draws |
| sidx | Rows sorted by total activity, ascending, with a stable sort, so tied rows keep their index order | What a pipeline that sorts by activity with a stable sort does |
| srnd | Rows relabeled with draw k of rel, then stable-sorted by total activity, so tied rows are in random order | Activity sorting with no information from the neuron index; averaged over draws |
| eg1 | Rows sorted by total activity, descending; tied rows ordered by their time pattern read as a binary number, with the last time bin most significant (the “EG” option of the published sort_binJ function) | An order fixed by the content of the response, independent of the neuron labels |
| eg2 | As eg1, with the first time bin most significant (the “EG2” option) | As eg1; shows whether the result depends on the direction in which time patterns are compared |

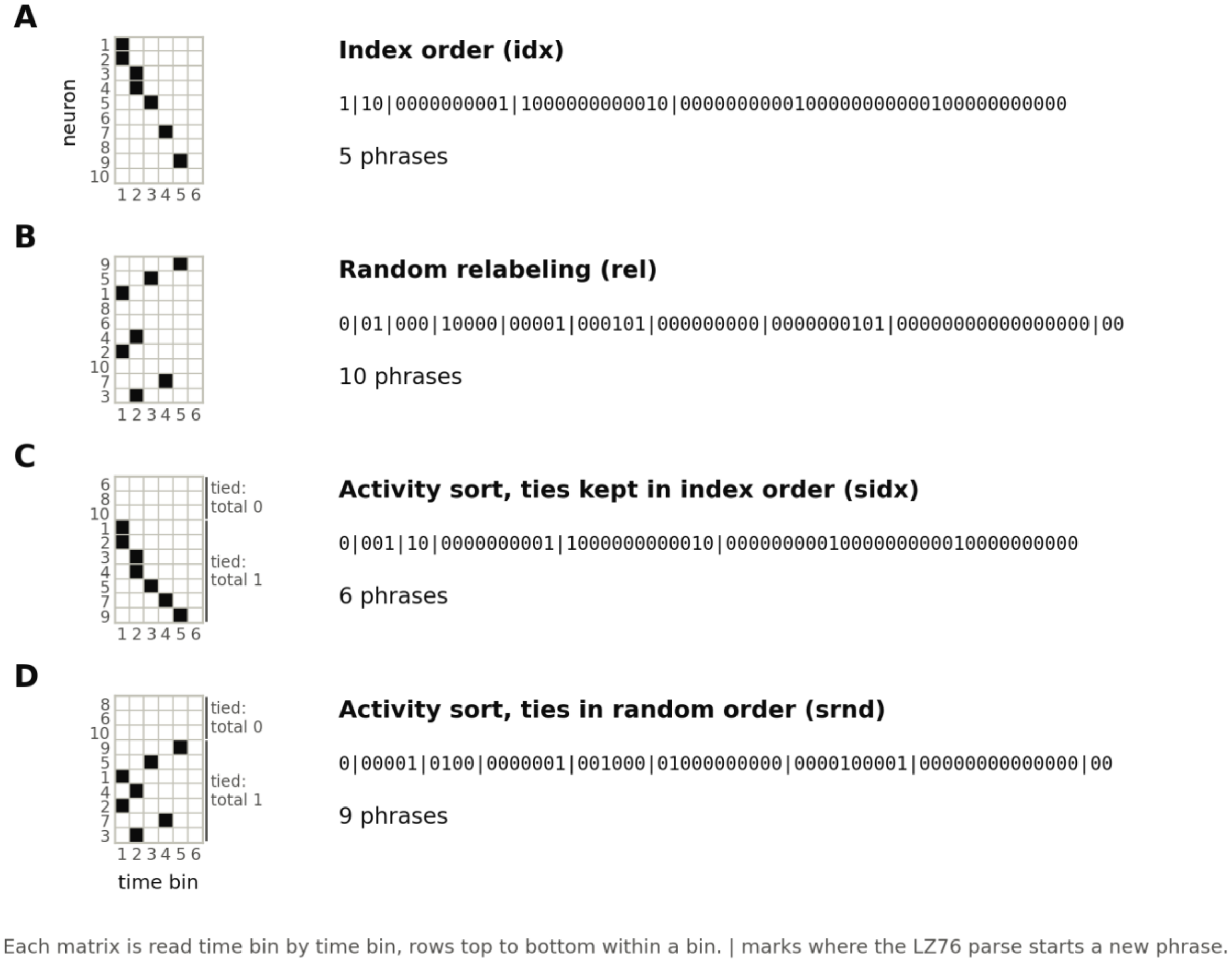

**Figure 1.** How row order changes the LZ76 parse (illustrative example). One 10 × 6 matrix under (A) index order, (B) random relabeling, (C) activity sort with index-ordered ties and (D) activity sort with random ties; | marks phrase boundaries.

### 2.6. Rewiring Sweep

The WS rewiring probability p took eleven values from 0 to 1 (0, 0.05, 0.1, 0.15, 0.2, 0.3, 0.4, 0.5, 0.6, 0.8 and 1.0) at all eight sizes with the same 20 seeds (1,760 networks). Within each size and seed, the perturbation targets and background weight were the same at every p. The weight was the primary WS weight except at $N = 1500$, where the sweep used 0.192 mV instead of 0.190 mV (Table S1), so at that size the $p = 0.1$ sweep networks differ from the primary WS networks in background weight only. At the other seven sizes they are the primary WS networks, so the two data sets contain 2,420 distinct networks. All 1,760 runs had baseline rates within 3–7 Hz (seed means 4.3–5.6 Hz), and all but nine, at $N = 100$ and 200, also met the CV criterion.

Because the lattice is built on the neuron index, rewiring also removes the link between index and connectivity: at $p = 0$, index neighbors are network neighbors, and at $p = 1$ the index carries no information about connections. A trend across p in index order therefore mixes the effect of rewiring on the response with the loss of that link, whereas a trend under random relabeling is not tied to the numbering.

## 2.7. Published Implementations

To test whether the order effects also arise with publicly available code, we analyzed the same binary matrices with two published Python implementations of the LZ step of PCI. The first is pci.py from PCIcalc (commit c16c9d3) [22], the code listed by EBRAINS as its Lempel–Ziv Perturbational Complexity Index tool [23]. The second is PCIevoked_uti.py from the updated example to which the PCIcalc documentation points (commit cdf1948) [24]. We took only the complexity computation from this code and used it unmodified apart from two run-time compatibility patches (Supplementary Methods); we do not claim equivalence with the original MATLAB implementations. Table 3 lists the pipelines. The value used was the last element of the time-resolved output, which covers the full response window, and the relabeled pipelines used the rel permutations (100 draws after extension under the precision rule).

Table 3. Pipelines of the published code.

| Code | Function and row order | Order of tied rows |
| --- | --- | --- |
| u_idx, u_rel | calculate, with no sorting; in index order and under random relabeling | Not applicable |
| r_idx, r_rel | calculate_pci_lower: rows sorted by total activity, ascending, with NumPy’s default argsort; all-zero rows removed; normalization by the original matrix size; in index order and under random relabeling | Not guaranteed; depends on the sorting code |
| s_idx | As r_idx, with a stable sort | Index order |
| n_idx, n_rel | PCIlz(sort_binJ(D, “STD”)): rows sorted by total activity with NumPy’s default sort, then reversed to descending order; all-zero rows kept; in index order and under random relabeling | Not guaranteed, then reversed |
| e_idx | PCIlz(sort_binJ(D, “EG”)): total activity descending; ties ordered by each row’s time pattern | By time pattern, independent of the neuron labels |

NumPy’s default sort does not guarantee the relative order of tied elements [25], and NumPy selects among optimized implementations at run time according to the processor’s instruction sets [26], so the results of the r_ and n_ pipelines can depend on the processor. We therefore computed the r_idx and r_rel pipelines under the native setting (AVX2) and again with the sort restricted to SSE instructions (NPY_DISABLE_CPU_FEATURES), using NumPy 2.3.3.

## 2.8. Synthetic Benchmark

Because the true difference between two networks’ responses is unknown, the network comparisons cannot show which row order gives the correct answer. We therefore used a synthetic benchmark with known generative differences to describe which kinds of structure each order and measure registers. Each of six scenarios (Table 4) compared two conditions, A and B, that differ in one property, with $T = 20$ bins, the eight network sizes, density $d$ equal to the median index-order response density of the primary networks at each size, and 20 replicate pairs per scenario and size. Row indices were random in every condition except S1-A.

In S1, B is A with its neurons renamed, so any difference can come only from the labels. In S2–S5, A and B have the same marginal distribution for each row or bin, but A has dependence between rows (S2, S3) or between the bins of a row (S4, S5). By the subadditivity of entropy [27], the generating process of A has lower entropy than that of B (in S3, conditional on the set of active rows). In S6, $H_2(1.5d) > H_2(d)$ because $d < 1/3$ at every size. These expectations apply to the generating processes, not to LZ estimates from single finite matrices, and some differences may be discounted by design: $PCI_z$ surrogates keep each row’s total (S5), and $c_{ent}$ and $PCI_z$ normalize for density (S6). The benchmark therefore describes a sensitivity profile, and we did not use it to select a preferred order.

Table 4. Scenarios of the synthetic benchmark.

| Scenario | Condition A | Condition B | Expected difference |
| --- | --- | --- | --- |
| S1, numbering only | Rows in groups of four identical copies of a Bernoulli(d) pattern, with the copies at adjacent indices | The same matrix with its rows randomly permuted | None, up to renaming |
| S2, duplicated rows | Rows in groups of four identical copies, at random indices | Independent Bernoulli(d) rows | A lower |
| S3, shifted copies | Each active row is a random circular shift of one of four motifs with k spikes | Each active row is an independent random pattern with k spikes; same number of active rows | A lower |
| S4, persistence | Each row is a two-state Markov chain with $P(1 \rightarrow 1) = 0.5$ and stationary density d | Independent Bernoulli(d) rows | A lower |
| S5, rate heterogeneity | Row rates drawn from a Beta distribution with mean d and coefficient of variation 1 | All rows at rate d | A lower |
| S6, density only | Bernoulli(d) rows | Bernoulli(1.5d) rows | A lower in $c_{obs}$; expected to be discounted by $c_{ent}$ and $PCI_z$ |

We analyzed each matrix under the six orders with all three measures, averaging rel and srnd over 50 draws. For S2–S6, we tested A − B at each size with the Wilcoxon signed-rank test over the 20 replicate pairs, with Holm correction across sizes. In S1, we tested idx and sidx in the same way, and eg1 and eg2 had to give identical values for A and B. Under rel and srnd, an S1 difference can come only from the finite number of draws, so we expressed it as z, the median difference divided by its Monte Carlo standard error (Supplementary Methods).

## 2.9. Surrogate Decomposition

To examine how the two surrogate types contribute to $PCI_z$, we regenerated the 100 surrogates of each matrix and summarized them by type. With a and b the mean $c_{obs}$ of the 50 column-permutation and the 50 row-shift surrogates, the separation was $(b - a)$ divided by the square root of the mean of the two within-type variances, and $pos = (c_{obs} - a)/(b - a)$ is the position of the observed value between the two means. When $b > a$ and the within-type spread is small relative to $b - a$, $PCI_z$ is approximately $z_2 = -1 + 2 \cdot pos$. We called a matrix separated when its separation exceeded 5, and separation prevalent at a size when at least 80% of the matrices of a condition met it. We added this descriptive analysis after the main results were known; the Supplementary Methods give the pattern we predicted before running it, the data it covered, and the variance share reported for the network responses.

## 2.10. Mechanism Analysis

We tested one proposed mechanism: when rows that tend to be active together are placed next to each other, the column-wise sequence contains more repeated patterns, and the LZ parse finds fewer phrases. Index order can do this in WS networks, where index neighbors are network neighbors, and sidx can do it through tied rows, which keep their index order. We measured the similarity between adjacent rows by the adjacent-row co-activation S, the fraction of active bins whose next row is active in the same or the next time bin:

$$S = \frac{\sum_{i=1}^{N-1} \sum_{t=1}^{T} B_{i,t} \max(B_{i+1,t}, B_{i+1,t+1})}{\sum_{i=1}^{N-1} \sum_{t=1}^{T} B_{i,t}} \tag{7}$$

where B is the binary matrix in the given order and $B_{i,T+1} = 0$. We also expressed S as a ratio to its mean over the first 20 relabelings of the same matrix, so that 1 is the value expected under random relabeling.

Five analyses stated before we ran them, four with reading rules (Supplementary Methods), used the primary networks and the WS sweep, with $c_{obs}$ as the primary measure and the seed as the unit of inference. The first asked whether, within a response, orders with higher S give lower $c_{obs}$ (across the 403 orders of each network, which share density and total activity). The second asked whether, across networks, the increase in S produced by an order is associated with its decrease in $c_{obs}$ beyond three covariates that do not depend on row order (partial Spearman correlation). The third asked whether the leak through tied rows differs between WS and ER. The fourth asked whether, in the WS sweep, the excess of S in index order and the decrease in $c_{obs}$ shrink together with rewiring. The fifth asked whether the rewiring trend that remains under relabeling is consistent with response density, tested by adjusting $c_{obs}$ for $H_2(d)$ and against $c_{obs}$ after shuffling the entries of each time bin. A sixth, exploratory analysis compared the srnd and eg1 rewiring trends.

## 2.11. Secondary Analyses

Three secondary analyses tested whether the order effects depend on the perturbation, the connection density and the bin width. The Supplementary Methods give their full methods and reading rules, together with a fourth, on the concentration of inter-module connections in Hybrid networks ($\alpha$ sweep). First, to separate the evoked response from structure already present in background activity, we simulated the five families and WS at $p = 0$ and $p = 1$ at $N = 500$ and 1000 with the perturbation and as a sham with a perturbation weight of 0 (280 pairs). Both runs of a pair received identical background input. The primary configuration, fixed before any test result, was $PCI_z$ under 100 relabelings (extended from 20; Table S2) with all neurons. Second, we simulated the same seven conditions at $k_{out} = 10$ and $N = 1000$ (140 networks), with the WS lattice still local in the index, recurrent weights scaled by $2/k_{out}$ and the background weight recalibrated for each family (0.195–0.196 mV). We defined the order dependence in advance as persisting if the ordering contrast $O_X = (WS - X)_{idx} - (WS - X)_{rel}$ was Holm-significant, in the same direction as at $k_{out} = 2$, for at least three of X = ER, SBM, Hybrid and BA. Third, we re-binned the saved spike times of the primary networks and the WS sweep at 2 ms ($T = 50$) and 10 ms ($T = 10$) and recomputed thresholds and surrogates.

## 2.12. Data Sets and Pre-specification

The original topology analyses of this data set, all in index order, were not pre-specified. With the original index-order findings already known, we specified in writing every neuron-order analysis reported here, apart from the additions listed below, before running it, along with its reading rule, where applicable (Supplementary Specification; for recorded responses, Supplementary Note S2). A deviation log (Table S2) lists the changes made afterwards, with their dates, their reasons and the results known at the time. We added some analyses after the relevant results were known: the density-related checks, the 200-draw precision check at $k_{out} = 10$, the descriptive family tests and the surrogate decompositions. The text identifies them as such, and they change no pre-specified reading.

The analyses used the data sets in Table 5. The sham pairs and the $k_{out} = 10$ networks were new simulations; all other network analyses reused the saved spike times of the main experiment.

Table 5. Data sets, row orders and numbers of draws.

| Data set | Size of data set | Network sizes | Row orders (draws per network) | Used for |
|---|---|---|---|---|
| Primary networks | 5 families × 20 seeds × 8 sizes = 800 networks | N = 100–3000 | idx, sidx, eg1; rel and srnd (200) | Topology comparison, leak through ties, mechanism |
| WS rewiring sweep | 11 rewiring levels × 20 seeds × 8 sizes = 1,760 networks | N = 100–3000 | idx, sidx, eg1; rel and srnd (200) | Rewiring trends, leak through ties, mechanism |
| Hybrid α sweep | 9 values of α × 20 seeds × 8 sizes = 1,440 networks | N = 100–3000 | idx; rel (20) | Inter-module concentration trend |
| Paired stimulated and sham runs | 7 conditions × 2 sizes × 20 seeds = 280 pairs | N = 500, 1000 | idx, rel (100); secondary: sidx, srnd (20) | Stimulation effect and its interaction with topology |
| Re-binned responses | Primary networks and WS sweep (2,560 networks) at 2 and 10 ms | N = 100–3000 | idx, sidx, eg1; rel and srnd (20; 100 at borderline sizes) | Dependence on bin width |
| Denser networks | 7 conditions × 20 seeds = 140 networks at $k_{out}$ = 10 | N = 1000 | idx, sidx; rel and srnd (100; 200 in a precision check) | Ordering dependence at higher connection density |
| Published-code pipelines | Primary networks and WS sweep (2,560 networks) | N = 100–3000 | Table 3 pipelines; relabeled pipelines (100); r_idx and r_rel also under SSE (20) | Published implementations |
| Synthetic benchmark | 6 scenarios × 8 sizes × 20 replicate pairs = 960 pairs (1,920 matrices) | N = 100–3000 | idx, rel, sidx, srnd, eg1, eg2; rel and srnd (50) | Sensitivity profile of the orders |

## 2.13. Statistical Analysis

Because seeds, perturbation targets and inhibitory neurons were shared across conditions within each size, we analyzed all comparisons as blocked designs with the seed as the unit of analysis, after averaging the random orders over draws within each network. Wilcoxon tests were two-sided. Paired comparisons used the Wilcoxon signed-rank test [28], with the matched-pairs rank-biserial correlation [29] as the effect size and 95% percentile bootstrap confidence intervals (CIs) for the median from 10,000 seed resamples [30]. We applied Holm’s correction for multiple comparisons [31] within the families stated below. Overall conclusions for the topology and ordering analyses required agreement between $PCI_z$ and $c_{obs}$; we also report results for single measures.

We repeated each topology analysis under every row order. At each size, we compared the five families with the Friedman test [32], with Kendall’s W [33] as the effect size and p-values Holm-corrected across the eight sizes. Wilcoxon tests of the 10 family pairs followed, Holm-corrected within each size. WS counted as significantly below family X when the corrected p was below 0.05 and the WS mean was lower. We tested trends across each sweep with Page’s test [34] in both directions, doubling the smaller one-sided p-value (capped at 1), with Holm correction across sizes. Trend strength was the mean within-seed Spearman correlation $\rho$ between the swept parameter and the outcome, and retention was a contrast or $\rho$ under a given order divided by its index-order value.

We applied a single reading rule, fixed before the corresponding results, under every order. An effect “holds” if WS is significantly below ER, SBM, and Hybrid at six or more of the eight sizes and the rewiring trend is significant and increasing at six or more sizes. In addition, the median retention must be at least 0.5 both for the WS contrasts (across contrasts and sizes) and for the rewiring correlation (across sizes). It is “absent” if either count is four or fewer or either median retention is below 0.5, and “partial” otherwise. “Absent” is a classification under this rule, not evidence that no effect exists. We report BA but did not include it in the rule, because of its size-dependent calibration. For random relabeling, we specified the rule before running the ordering control, together with the statement that if the WS result was absent, we would reframe the paper around the ordering dependence of LZ-based measures.

The order effect was $(WS - X)_{idx} - (WS - X)_{rel}$ for X = ER, SBM and Hybrid and $\rho_{idx} - \rho_{rel}$ for the rewiring sweep. The leak through tied rows was the same comparison between sidx and srnd. We tested both within seeds with the Wilcoxon signed-rank test, with Holm correction across the 8 sizes × 3 contrasts and, for $\rho$, across the 8 sizes. The criterion for a leak was that the WS contrasts were significantly lower and $\rho$ significantly higher under sidx at six or more sizes. We applied the same rule to the published-code pipelines (r_idx versus r_rel, s_idx versus r_rel and n_idx versus n_rel) within each processor setting.

We compared the Monte Carlo error from the finite number of draws [35] with the half-width of each seed-bootstrap confidence interval (target 0.10). Where a primary statistic missed the target, we extended the draws from 20 to 100 and then 200 (100 for the published code) and recomputed every test in each affected Holm family (Supplementary Methods; remaining error in Table S3).

## 2.14. Application to Recorded Responses

To test whether the order dependence appears in recorded data, we analyzed public Neuropixels recordings from 15 mice (inclusion rules in Supplementary Note S2) that received single intracortical electrical pulses during wakefulness and during isoflurane anesthesia [36,37]. The source study [36] used male and female C57BL/6J mice under protocols approved by the Allen Institute’s Institutional Animal Care and Use Committee (protocols 1703 and 2003); we performed no new animal procedures. For each mouse, we built one binary matrix per state from the same units in the stimulated cortex (14–132 units) and the same number of trials in both states (38–117 trials). We counted spikes 2–302 ms after the pulse in 5 ms bins and set a bin to 1 when its trial-summed count exceeded a bootstrap threshold derived from the baseline. We read the rows of each matrix in depth order, under 100 random relabelings and, as in the simulations, after activity sorting with ties broken by depth order or at random. The primary outcome was the state-by-order interaction I: the awake–anesthesia difference in $PCI_z$ under depth order minus the same difference under relabeling. We tested I across mice with an exact sign-flip signed-rank test [28] and summarized it by the Hodges–Lehmann estimate, with a 95% confidence interval obtained by inverting the test [38]. In advance, we defined as negligible any change with a magnitude less than 10% of the magnitude of the state difference under random order.

# 3. Results

## 3.1. Topology Comparison in Index Order

Out of the 800 primary networks, 755 (94.4%) met the baseline criteria; 40 of the 45 exceptions were BA networks. Fig. 2 shows the three WS contrasts and the rewiring trend under the four row orders; blue marks the label-dependent orders, orange the label-free ones, and dashed lines the activity-sorted orders. Read in index order, $PCI_z$ differed among families at every size (Friedman test, Holm-corrected $p < 10^{-4}$, Kendall’s $W = 0.36–0.61$). WS had the lowest mean $PCI_z$ at every size (Fig. 2) and was significantly below ER, SBM and Hybrid at seven of the eight sizes (all but $N = 100$) and below BA from $N = 200$ onward (Fig. S1). With $c_{obs}$, WS was below ER, SBM and Hybrid at six sizes ($N \geq 500$), and with $c_{ent}$ at all eight. The family effect and the WS minimum remained in complete in-regime seed blocks. Complexity also increased with rewiring at every size in all three measures (Page tests, Holm-corrected $p < 10^{-8}$; mean within-seed $\rho$ +0.60 to +0.96 for $PCI_z$). These are the two findings of the original analysis: a WS deficit and increased complexity with rewiring.

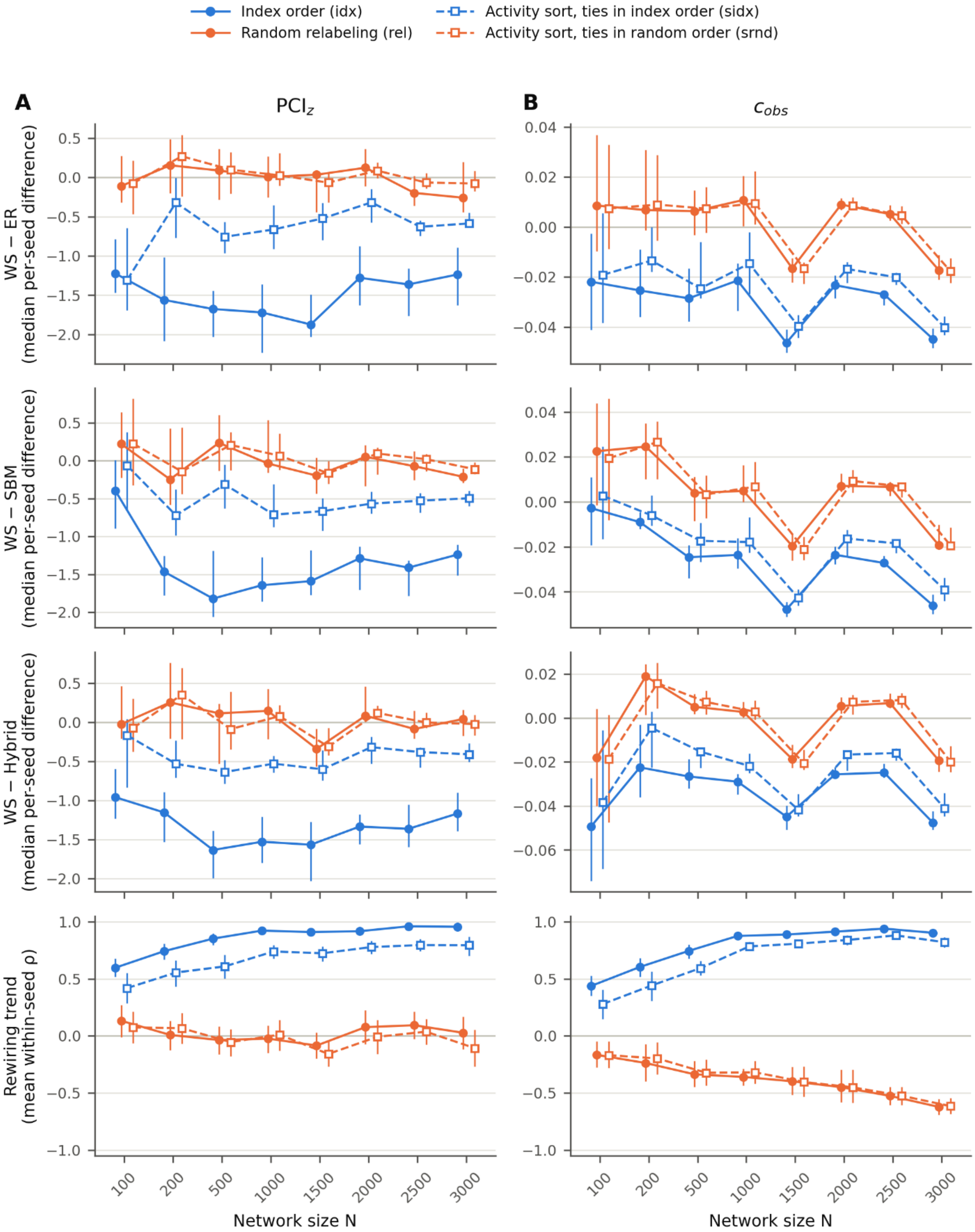

**Figure 2.** WS contrasts (rows 1–3) and the rewiring trend (row 4) under four row orders, for (A) $PCI_z$ and (B) $c_{obs}$. Error bars: 95% bootstrap confidence intervals over 20 seeds.

### 3.2. Topology Comparison Under Random Relabeling

Under random relabeling (200 relabelings per network), neither finding survived in $PCI_z$ (Fig. 2): WS was significantly below ER, SBM and Hybrid at none of the eight sizes, and no size showed a significant rewiring trend. With $c_{obs}$, WS remained below all three at $N = 1500$ and 3000, the two sizes at which WS used a lower background weight than ER, SBM and Hybrid (0.190 instead of 0.192 mV). Because in $c_{obs}$ and $c_{ent}$ WS was below them at these sizes under every row order, these deficits may reflect the calibration rather than topology. By the pre-specified rule, the WS result was absent under relabeling in both measures. Relabeling raised the mean $PCI_z$ of WS by 1.2–1.9 at every size but changed the other families by at most 0.3. Tested within seeds, the order effect, index order minus relabeling, was significant at all eight sizes for all three WS contrasts and the rewiring correlation in all three measures. At $N = 1000$, index order lowered the WS contrasts by a median of 1.62–1.83 $PCI_z$ units relative to relabeling. The counts used by the rule were identical with 20 and 200 relabelings (Table S3).

Family differences remained, but in a different pattern (Table S4). For $PCI_z$, the Friedman test was significant at five sizes ($W = 0.17–0.32$), and every significant pairwise difference involved BA, which scored below every other family, WS included; given BA’s size-dependent calibration and out-of-regime networks, we do not interpret this as a topology effect. In $c_{obs}$, the WS contrasts changed direction with size, and complexity decreased with rewiring at all eight sizes ($\rho$ −0.17 to −0.62), whereas $c_{ent}$, which normalizes for density, showed no trend, consistent with the slight fall in response density with rewiring (see Section 3.5).

### 3.3. Paired Stimulated and Sham Runs

Under relabeling, stimulation raised $PCI_z$ above the matched sham runs in every condition (median +0.39 to +1.48 across conditions at $N = 1000$; Holm-significant in all seven conditions at both sizes), without significant differences among families (Friedman $p = 0.45$ and 0.14 at the two sizes). The increase remained when we excluded the rows of the perturbed neurons. Stimulation did not detectably change the relabeled WS contrasts: none of the 10 interaction contrasts, $(WS - X)_{stimulated} - (WS - X)_{sham}$ for X = ER, SBM, Hybrid and BA and for the rewiring contrast, at two sizes, was Holm-significant in any measure (Fig. S2), although confidence-interval half-widths of 0.5–1 $PCI_z$ units do not establish equivalence.

In index order, by contrast, the WS deficit was already present without stimulation: in $c_{obs}$ and $c_{ent}$ every sham $WS - X$ and rewiring contrast was Holm-significant, and in $PCI_z$ three of the four contrasts at $N = 1000$. Stimulation enlarged this deficit in $PCI_z$ but slightly reduced it in $c_{ent}$ at $N = 1000$, so the index-order deficit is not specific to the evoked response.

The stimulation effect itself depended on row order: in $PCI_z$ it was mostly small and not significant under the activity-sorted orders (for ER at $N = 500$, +1.68 under relabeling, +0.20 under sidx and +0.44 under srnd), whereas $c_{obs}$ rose under every order. Holm-level conclusions were the same with 20 and 100 relabelings, and in-regime runs changed no primary reading.

### 3.4. Leak Through Tied Rows After Activity Sorting

PCI and the sorted pipelines of both tested implementations sort the rows by total activity before compression. In these networks, 39–44% of neurons were silent in the response window, and the order of these identical rows cannot matter. The active rows, however, had only 3.2–5.0 distinct totals on average, so a stable sort leaves most of them in index order within tie groups whose time patterns differ.

The leak through ties, sidx minus srnd (Fig. 2, dashed lines), was present by the pre-specified rule in all three measures. It was significant for all three WS contrasts at seven ($PCI_z$) or eight ($c_{obs}$, $c_{ent}$) of the eight sizes and for the rewiring correlation at all eight. For the WS contrasts it was typically −0.3 to −0.9 $PCI_z$ units. With random ties the WS result was absent, as under relabeling. With index-ordered ties it was partly retained (WS deficit at six sizes and increasing rewiring trend at all eight, in both $PCI_z$ and $c_{obs}$; 38% of the index-order contrasts retained in $PCI_z$ and 73% in $c_{obs}$). The rule therefore read “absent” for $PCI_z$ and “holds” for $c_{obs}$, and we give no single reading for sidx.

The same leak appeared in both published implementations. PCIcalc’s unsorted pipeline reproduced both original findings in index order at all eight sizes, and both were absent under relabeling apart from WS deficits at N = 1500 and 3000 and a trend at N = 100. With 100 relabelings, the leak was present in every sorted pipeline. The WS contrasts and the rewiring correlation were significant at six and eight sizes for PCIcalc’s calculate_pci_lower, six and seven for the updated example’s sort_binJ “STD” and eight and eight with a stable sort (all misses at N = 100–200). At N = 500–3000, the leak lowered the WS contrasts by 0.055–0.075 units of the published code’s PCI (0.096–0.118 with a stable sort) and raised the rewiring correlation by 0.79–1.29 (Fig. 3; pipeline codes as in Table 3). A user of either published pipeline working from index-ordered matrices would have found a significant WS deficit at six of the eight sizes and an increasing rewiring trend at all eight.

NumPy’s default sort is not stable, yet it did not randomize tied rows: co-activation of index neighbors in WS was 2.9–4.1 times its relabeled value with the published sort, compared with 4.1–5.1 with a stable sort and 1.9–2.1 with random ties. The sorted order of PCIcalc’s index-order pipeline differed between the native AVX2 and the SSE-only setting in all 2,560 networks, and the values by a median of 0.013 and at most 0.195 (Fig. S3); the leak was present under both (−0.06 to −0.07 with AVX2, −0.04 to −0.05 with SSE). We did not test other settings in the full analysis, including AVX-512.

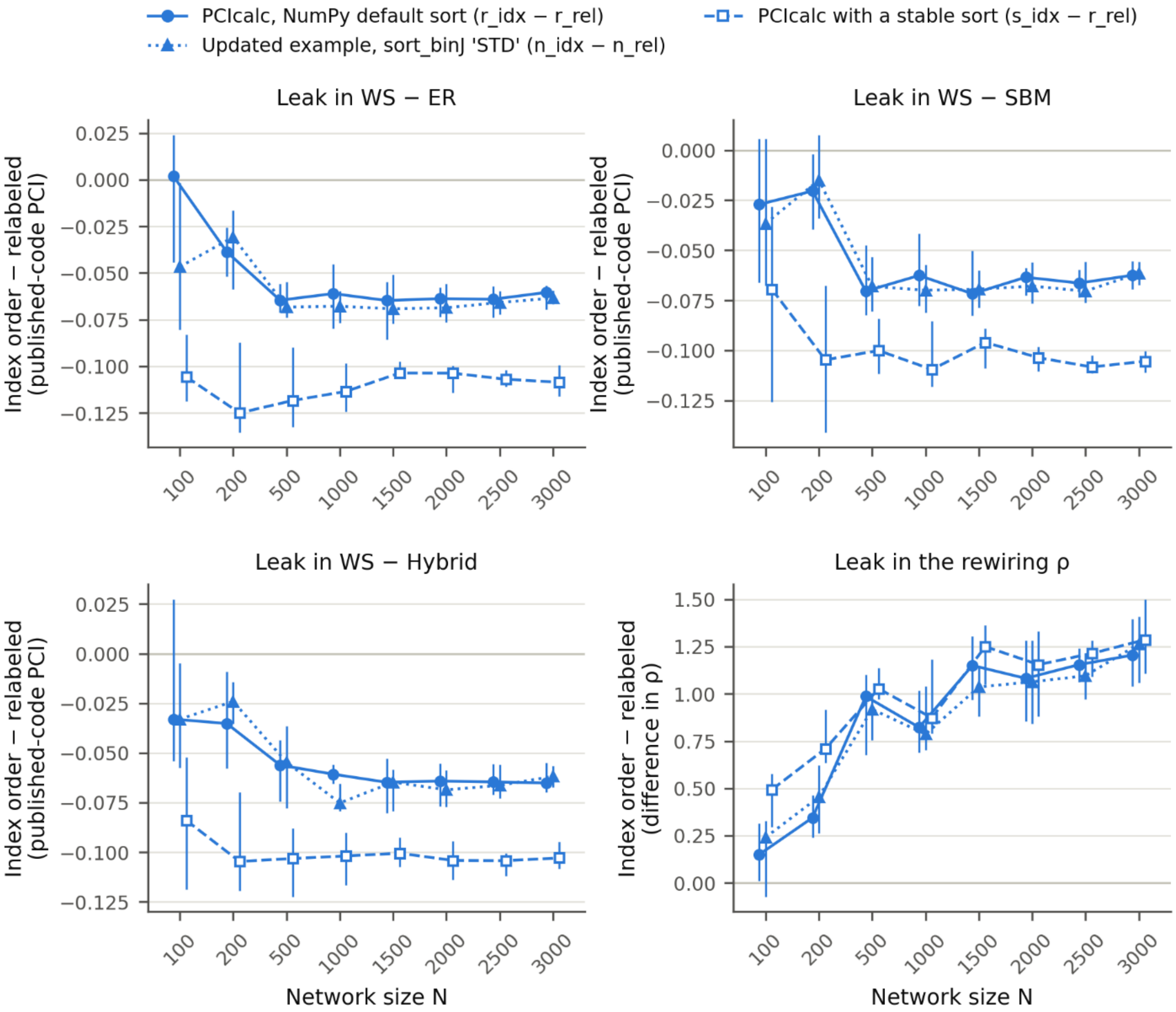

**Figure 3.** Leak of index order through tied rows in the published implementations. Per-seed difference between each pipeline applied in index order and after random relabeling (mean of 100 relabelings), for the three WS contrasts (units of the published code’s PCI; Table 3) and the rewiring correlation ρ. Medians with 95% bootstrap CIs.

### 3.5. Mechanism of the Order Effects

The order effects followed adjacent-row co-activation (Fig. 4A). As a multiple of its value under random relabeling, S was 3.5–4.3 in WS in index order but 1.0–1.4 in the other families, 4.1–5.1 in WS with activity sorting and index-ordered ties, and about 2 with random ties, the level produced by activity sorting alone (1.9–2.1 in WS, up to about 2.8 in BA). In the WS sweep at $N = 1000$, rewiring brought it down from 4.8 to 1.0 in index order and from 5.4 to 2.0 with index-ordered ties (Fig. 4B).

In the rewiring sweep (Fig. 4B–D), the excess of S in index order over relabeling fell from about +0.44 at $p = 0$ to about 0 at $p = 1$, and the $c_{obs}$ and $PCI_z$ deficits shrank with it to about 0 (within-seed $\rho$ −0.85 to −1.00 for $c_{obs}$ and −0.57 to −0.85 for $PCI_z$). The index-order component of the original rewiring trend therefore disappears as rewiring removes the co-activation of index neighbors. This does not show that every rewiring effect is artificial.

Within single responses, orders with higher S gave lower complexity: across the 403 orders of each response, S and $c_{obs}$ were negatively correlated in every network (median $\rho$ −0.70 to −0.77; $PCI_z$ −0.50 to −0.75). This reflects differences between order types; among the random relabelings alone, S hardly varied and was not associated with $c_{obs}$. Across networks, the change in S produced by an order was associated with the change in $c_{obs}$ beyond the covariates (partial correlations −0.36 to −0.69, with intervals below zero at all eight sizes for both index order versus relabeling and index-ordered versus random ties, also for $PCI_z$). By the pre-specified rules these results are consistent with the proposed mechanism; they do not establish it as the only mechanism or show how much of the order effect it explains. The leak through ties was also much larger in WS than in ER, raising S by 0.30–0.35 and lowering $c_{obs}$ by 0.022–0.026 relative to ER at every size (Holm-corrected $p = 1.5 \times 10^{-5}$), although the two families differ in more than their numbering.

Under relabeling, the decreasing $c_{obs}$ trend was consistent with response density: adjusting $c_{obs}$ for $H_2(d)$ moved the mean within-seed correlation, across sizes, from between −0.62 and −0.17 to between −0.06 and +0.18, with no significant residual trend at any size (Holm-corrected $p \geq 0.096$). This shows consistency with density, not that density causes the trend. Relabeled $c_{obs}$ was also almost unchanged when we removed neuron identities by shuffling each time bin’s entries (median ratio 0.996–1.002), so in these sparse, short responses averaged random-order $c_{obs}$ has limited sensitivity to identity-dependent structure.

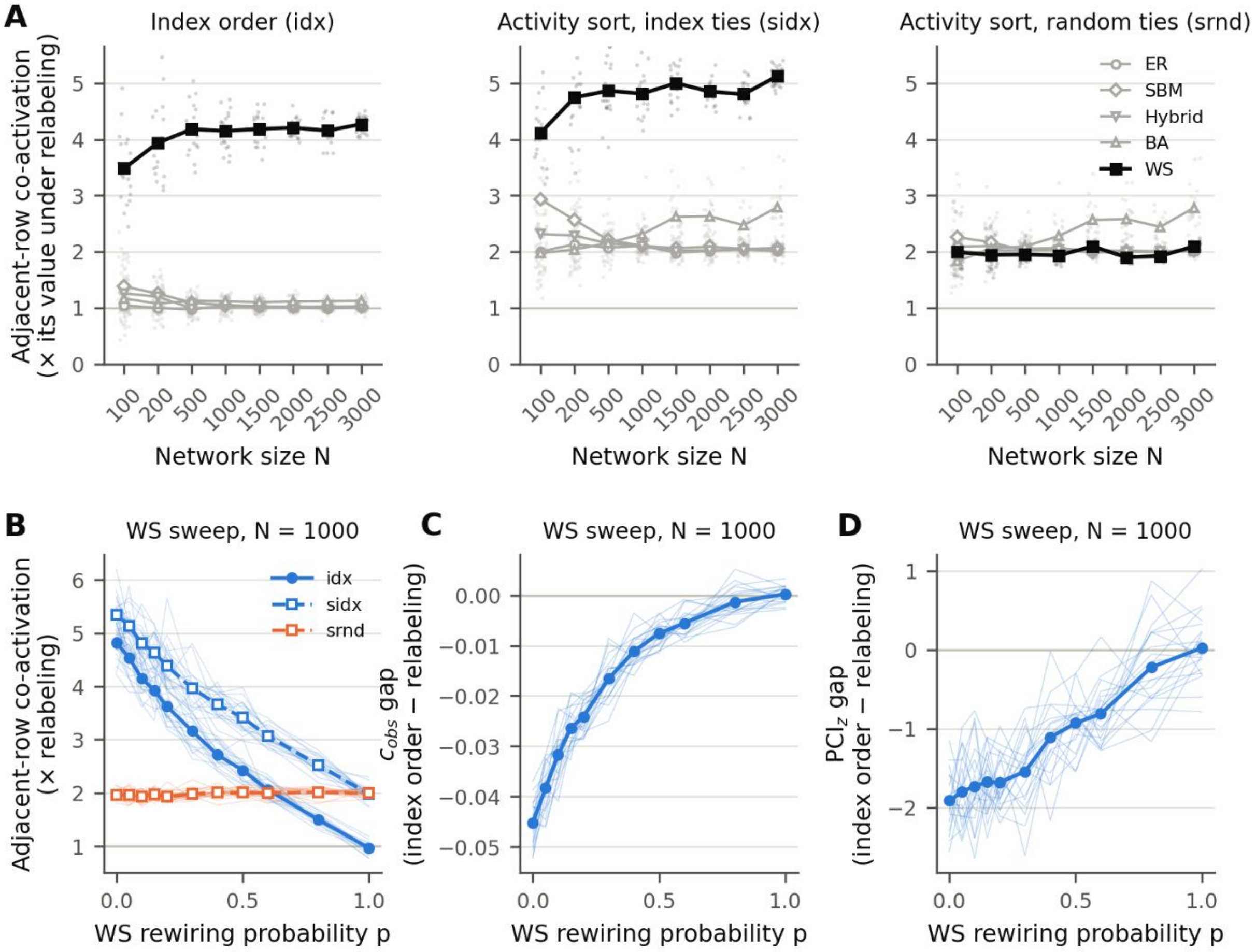

**Figure 4.** Adjacent-row co-activation and the order effects. (A) Co-activation ratio by family, size and row order (1 = value under random relabeling). (B–D) WS rewiring sweep at N = 1000: (B) co-activation ratio; (C) $c_{obs}$ and (D) $PCI_z$, index order minus relabeling. Thick lines are means; gray dots (A) are individual networks and thin lines (B–D) individual seeds.

### 3.6. What Label-Free Orders Detect

Three label-free orders gave three different rewiring results (Fig. 5). Under random relabeling, the unsorted published pipeline showed no rewiring trend at any size except N = 100. With activity sorting and random ties, both published sorted pipelines showed a decreasing trend at two or three of the largest sizes (N = 1500–3000; ρ −0.19 to −0.32), as did $c_{ent}$ with random ties in our pipeline. With ties ordered by their time pattern (“EG”), complexity increased with rewiring at all eight sizes (ρ +0.17 to +0.48), and WS was significantly below ER, SBM and Hybrid at N = 1500–3000, including N = 2000 and 2500, where the calibration difference does not apply.

The “EG” order removes the neuron labels exactly, giving an identical sorted matrix under all 20 relabelings of all 2,560 networks, but it is a different reading of the response, not a neutral one. The “EG” pipeline and the unsorted pipeline under relabeling compute complexity with functions that return identical values on the same matrix (checked on random matrices before every run;

Supplementary Methods), so they differ only in row order. Yet one showed an increasing rewiring trend at every size and the other only at N = 100. The increase under “EG” was not consistently related to adjacent co-activation (exploratory; within-seed ρ −0.55 to +0.28). Label-free orders therefore remove the dependence on numbering, but they do not agree on what remains.

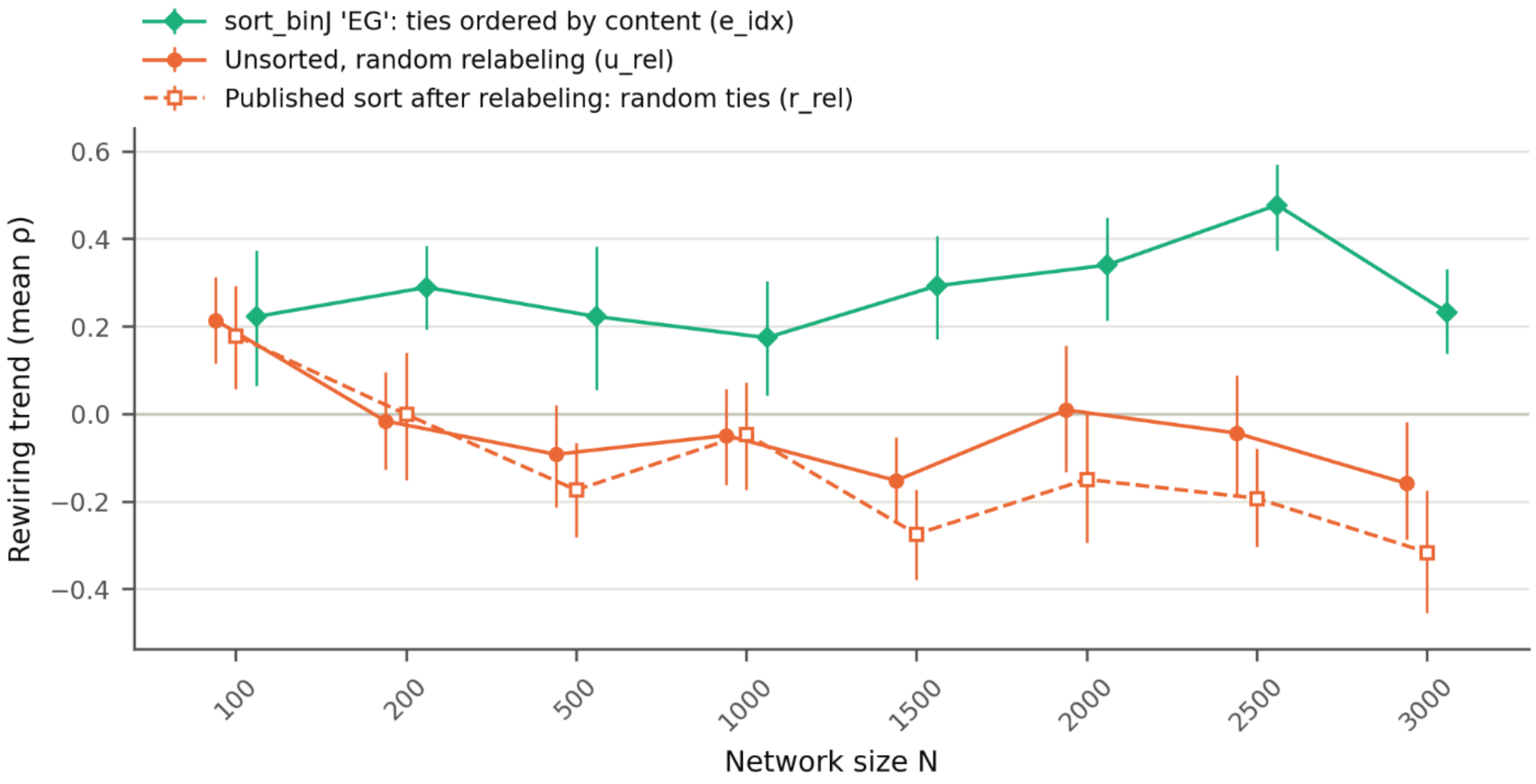

**Figure 5.** Rewiring trend of the published code under three label-free orders. Mean within-seed Spearman ρ between rewiring probability and the published code’s PCI, with 95% bootstrap CIs; we averaged each relabeled pipeline over 100 relabelings.

The synthetic benchmark shows the same pattern with known structure (Fig. 6). In scenario S1, where B is A with its neurons renamed, eg1 and eg2 gave identical values for A and B in every replicate, size and measure, and random relabeling and random-tie sorting gave differences consistent with the finite number of draws (48 comparisons; median $|z|$ 0.72, 2% beyond ±2). The label-dependent orders created large differences from naming alone: in $c_{obs}$, A − B was −0.108 to −0.133 in index order and −0.085 to −0.121 with index-ordered ties, significant at all eight sizes (Fig. 6A).

In S2–S6, each order registered a different set of structures (Fig. 6B). In Fig. 6B, purple cells mean that condition A scored lower than B, the direction expected for an ideal compressor, and brown cells mean that A scored higher. Random relabeling registered the fewest: across most sizes, only the density difference (S6), in $c_{obs}$ and $c_{ent}$, and persistence (S4) in $c_{ent}$, with isolated detections at one or two sizes, and nothing in $PCI_z$. Activity sorting with random ties registered persistence and rate heterogeneity (S4, S5) in $c_{obs}$ and $c_{ent}$, and duplicated rows (S2) in $c_{ent}$ and $PCI_z$, but not shifted copies (S3). The content-ordered sorts registered duplicated rows and shifted copies (S2, S3) in $c_{obs}$ and $c_{ent}$, but scored persistence and rate heterogeneity in the opposite direction to the entropy expectation: condition A, generated with less entropy, scored higher. No order registered all four kinds of structure (S2–S5) in the expected direction in any measure. Paired density differences in S2–S5 were not significant after Holm correction, although this does not show that the densities were equal. As expected, $PCI_z$ did not detect rate heterogeneity (S5) under any order or density (S6) under five of the six (under eg2, A scored higher at three sizes), whereas $c_{ent}$ did not fully discount density (S6 significant at five to seven sizes).

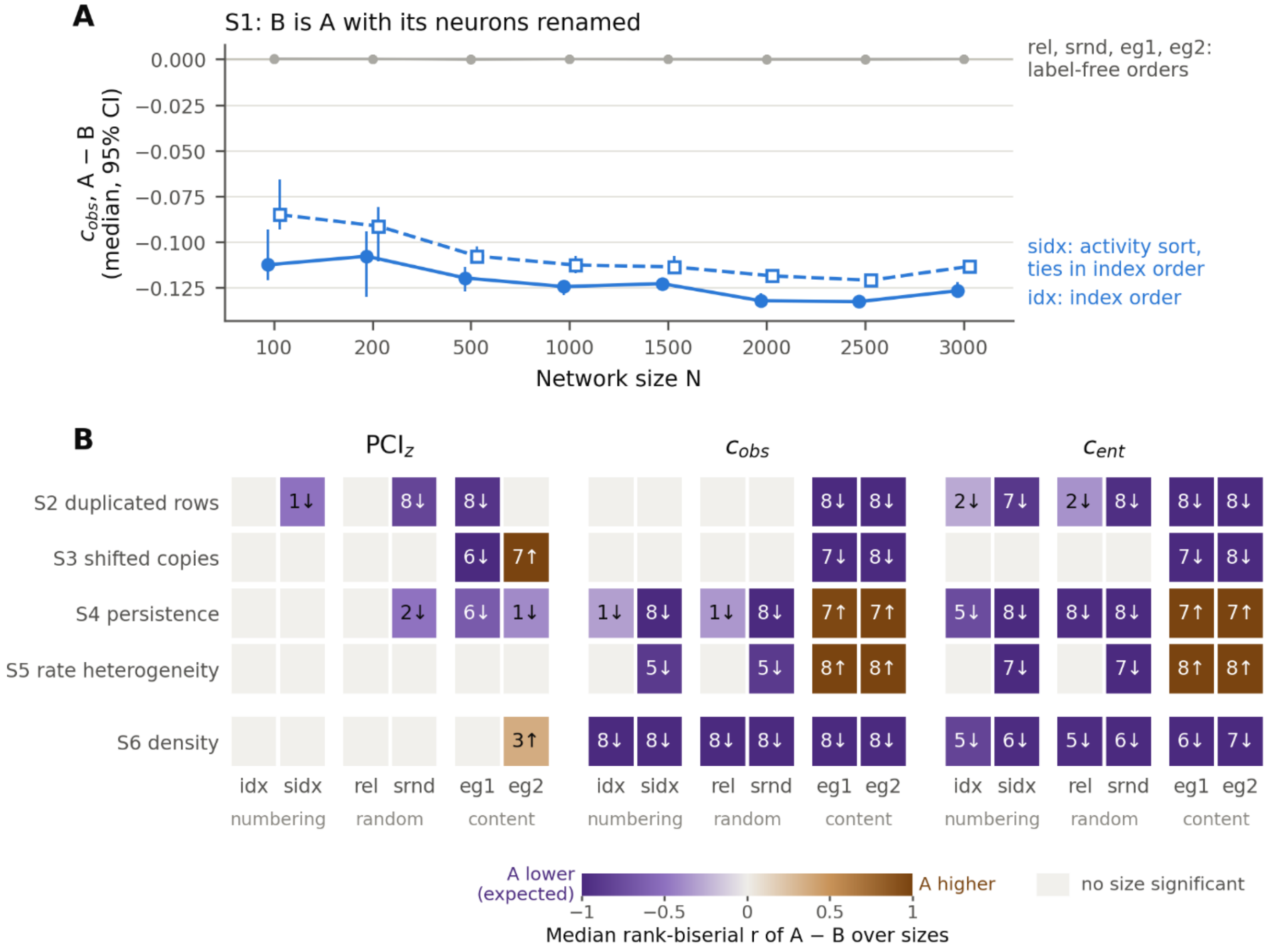

**Figure 6.** Synthetic benchmark. (A) S1, in which B is A with its neurons renamed: $c_{obs}(A) - c_{obs}(B)$ by network size (median, 95% bootstrap confidence interval); the four label-free orders are in gray. (B) S2–S6: number of sizes at which A was significantly lower (↓) or higher (↑) than B; color, median rank-biserial correlation of A − B over sizes; gray, no size significant.

Under the content-ordered sorts, $PCI_z$ was close to −1 for both conditions at most sizes, and eg1 and eg2 disagreed in S2 and S3, whereas $c_{obs}$ and $c_{ent}$ agreed between them. The surrogate decomposition accounts for this (Fig. 7; panel A shows one S2 matrix at N = 1000). Column permutations keep the content-ordered structure within each column, whereas circular row shifts generally disrupt it. Under eg1 and eg2, the two surrogate types were separated in at least 80% of matrices at six to eight of the eight sizes in every scenario, with the observed complexity close to the column-permutation cluster. In more than 99% of the 3,360 separated matrix–order pairs, $PCI_z$ was within 0.1 of $z_2 = -1 + 2 \cdot pos$. $PCI_z$ was thus close to −1 when the observed value coincided with the column-permutation cluster and as low as −2.5 when it lay below it (S3 under eg2). Under random relabeling and random-tie sorting, this separation was not prevalent at any size. Under content-ordered sorting, $PCI_z$ therefore mainly reflects where the observed complexity lies relative to the column-permutation surrogates, and differences in $PCI_z$ between conditions cannot be read as differences in response complexity without examining each matrix’s surrogate distribution.

The same separation occurred in the network responses (Fig. S4). In WS networks read in index order or with index-ordered ties, the two types were separated in every network from N = 500 upward, the gap between their means accounted for 96–99% of the pooled surrogate variance (medians), and $PCI_z$ was within 0.1 of $z_2$ in every separated network. Separation was rare in the other families in index order (at most 20% of networks) and under relabeling (no WS, ER, SBM or Hybrid network, at most 25% of BA networks). Contrary to the pattern stated before this check, activity sorting with random ties also produced separation in larger networks: in 80–100% of the networks of every family at N = 2500–3000.

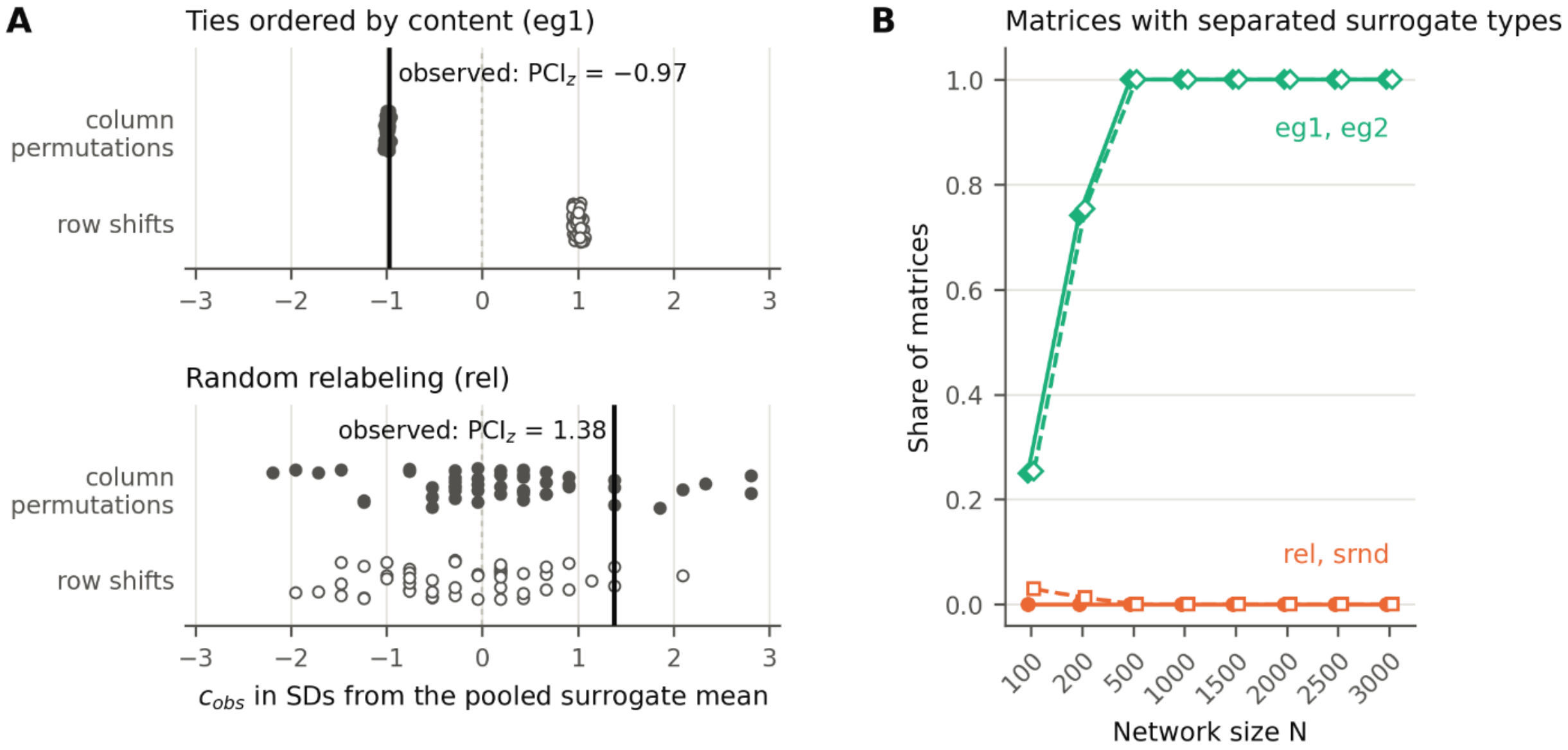

**Figure 7.** Surrogate types in the benchmark. (A) The 100 surrogates of one S2 matrix (N = 1000) under eg1 and rel, in SDs from the pooled surrogate mean (dashed line); the observed value (solid line) lies at its $PCI_z$. (B) Share of matrices with separated surrogate types.

## 3.7. Bin Width, Connection Density and Inter-Module Concentration

At bin widths of 2 ms and 10 ms, the order effect replicated in every measure: index order lowered all three WS contrasts and raised the rewiring correlation relative to relabeling at all eight sizes, and the leak through ties was present at both widths. Under relabeling, no WS deficit in $PCI_z$ appeared at either width. What remained under the label-free orders depended on the bin width. The random-order $PCI_z$ trends were weak and changed direction between widths. With rewiring, $c_{ent}$ decreased at five or six sizes at 2 ms but at most two at 5 and 10 ms, and $c_{obs}$ decreased at six to eight sizes at every width, consistent with the density effect. None of these met the “holds” reading (Table S5). The Monte Carlo error of most statistics stayed above the 0.10 target even after we extended borderline cells to 100 draws (187 of 192 statistics at 2 ms and 163 of 192 at 10 ms).

At $k_{out} = 10$ ($N = 1000$), all 140 networks were in regime, and the ordering dependence persisted by the pre-specified rule (Table S6): $O_X$ was Holm-significant, in the same direction as at $k_{out} = 2$, for all four WS contrasts in both $PCI_z$ and $c_{obs}$. The effect was much smaller: with 100 draws, the $k_{out} = 10$ median was 0.31–0.37 of the $k_{out} = 2$ median for $PCI_z$ and 0.06–0.11 for $c_{obs}$. Two $c_{obs}$ contrasts were close to the threshold (Holm-corrected $p = 0.043$), and for Hybrid the bootstrap interval included zero in both measures. A repetition with 200 draws, added because the Monte Carlo error exceeded the target for 7 of the 10 primary statistics, changed no reading. The leak through ties was detected in $c_{obs}$ but not in $PCI_z$ (Holm-corrected $p = 0.054$–$0.114$), so we draw no conclusion about it at $k_{out} = 10$.

Concentrating inter-module edges in the Hybrid networks ($\alpha$ sweep; Supplementary Methods) produced no significant trend in any measure at any size, in index order or under relabeling.

### 3.8. Recorded Responses

In the recordings, depth order did not detectably change the awake–anesthesia contrast (Hodges–Lehmann estimate of $I$, 0.024 $PCI_z$ units; 95% CI −0.384 to 0.500; exact sign-flip signed-rank $p = 0.762$; 15 mice; Fig. S5). The interaction size relative to the state difference under random order remained unresolved: its joint-bootstrap interval, −84.0% to 44.2%, extended beyond the pre-specified ±10% tolerance. The tests for the companion measures, the within-state comparisons and the comparison of activity sorting with depth-ordered versus random ties were also not significant (Supplementary Note S2, Tables S7 and S8). Across the sensitivity analyses, the estimate ranged from −0.180 to 0.145 $PCI_z$ units, and every confidence interval included zero. Adjacent-row co-activation $S$ was modestly higher under depth order than under relabeling (median ratio 1.18 awake and 1.44 under anesthesia, compared with 3.5–4.3 for WS in index order in the simulations), but the predicted association between this excess co-activation and the complexity shift across mice was not detected.

## 4. Discussion

LZ-based complexity computed from a column-wise flattened response matrix depends on row order, and in our networks this dependence produced topology effects. Both original findings appeared in index order and were absent under random relabeling by the pre-specified rule. The difference between the two orders was significant within seeds at every size, and the index-order deficit was already present in sham runs. The original interpretation, that these measures are selectively sensitive to the local structural regularity of WS networks, is therefore not supported once neuron order is controlled.

That the LZ complexity of interleaved sequences depends on their order is known. Zozor et al. [10] showed it for two sequences and proposed an order-invariant joint complexity, and Casali et al. [2, Supplementary Materials] noted that the proper value would be the minimum over all row orders and sorted sources by activity as an approximation. They supported the sort by its correlation ($r = 0.95$ across 208 sessions) with a transposed computation, $PCI^T$, described as not depending on source order; the same parse applied to the transposed matrix does depend on it (Supplementary Note S1). This does not affect the reported correlation, but a correlation across sessions does not show that the sort reaches the minimum within a session. What the present results add is how large the consequences of order dependence can be when numbering follows network structure, how they pass through activity sorting and published code, and how they interact with normalization.

The order effects followed adjacent co-activation: when rows that are active together are read next to each other, the sequence contains more repeated patterns and the LZ parse finds fewer phrases. Common network generators, such as those in NetworkX [39], number nodes by lattice position, module block or order of arrival, and such numbering can confound a comparison whenever neurons close in the order are co-active to different degrees in the conditions compared. Recordings have analogous arrangements, such as channel order, units sorted by depth or the ordering of reconstructed sources. Of these, we tested only depth order, in one mouse data set: an effect on the awake–anesthesia contrast was not detected, but practically meaningful changes could not be excluded (Section 3.8).

Sorting rows by total activity, as published PCI pipelines do, is not by itself a control for neuron order. In sparse, short responses, many active rows share their total with rows of a different time pattern, so the tie rule decides much of the serialization. A stable sort keeps these rows in index order, and NumPy’s default sort kept much of the index structure and changed single-network results between processor settings. Removing the labels altogether did not settle what the measures detect either: three label-free orders gave three different rewiring results, and in the benchmark each registered a different set of structures. Where the labels are meant to be irrelevant, invariance to them is therefore necessary for a fair comparison but not sufficient for an accurate one, and choosing a row order is part of defining what an LZ measure detects.

Normalization interacted with row order. When the two surrogate types of $PCI_z$ formed separate clusters, as under content-ordered sorting and in WS networks read in index order, $PCI_z$ mainly reflected where the observed value lay relative to them. Two content-ordered sorts that differ only in which end of the time pattern breaks ties disagreed, in opposite directions in S3. We did not quantify how much of the index-order WS contrast this separation accounts for. A surrogate-normalized score should therefore be interpreted together with the row order and the surrogate procedure, because a surrogate test measures structure relative to the properties its surrogates preserve [40]. Requiring agreement between $PCI_z$ and $c_{obs}$ checks whether a finding persists without normalization, but it is not independent validation, because both share the same LZ count.

Controlling neuron order does not show that topology has no effect on response complexity. Under relabeling, perturbation raised $PCI_z$ in every condition without significant differences among families. What remained cannot be separated from differences in drive and density in this design: lower complexity of BA networks, $c_{obs}$ differences, including those at the two sizes where WS used a different background weight, and a $c_{obs}$ rewiring trend that followed response density. We made a planned drive-sensitivity check optional after the relabeled WS contrast was not detected, and did not run it (Table S2).

For studies that compare LZ-based complexity between conditions, we suggest a short check (Box 1). This parallels the recommendation to test TMS-EEG findings across several cleaning pipelines, because changing a single preprocessing step can alter the evoked response [41]. The check is conditional: no tested order registered every kind of benchmark structure in the expected direction, and we do not recommend one for all purposes.

**Box 1. Checking an LZ comparison for row-order effects**

1. Report the row order and the tie rule, and, where a default sort is used, the software version and processor.

2. Count the ties that matter: active rows that share their total with a row of a different time pattern. Identical rows, such as silent ones, cannot change the result.

3. Repeat each key comparison under random relabeling, or with random tie order, averaged over enough draws, and report the change and its Monte Carlo error. A meaningful order, such as a fixed channel layout, can be used deliberately, but the measure then includes the arrangement, and this should be stated.

4. For a surrogate-normalized measure, inspect the surrogate types separately and check whether they form separate clusters.

5. If a deterministic label-free order is preferred, check its sensitivity profile on synthetic data with known differences of the kind the study aims to detect.

The code release includes a runnable implementation of steps 2–4 (see Data and Code Availability). The joint LZ complexity of Zozor et al. [10], used with multichannel brain recordings [42], is order-invariant, but it treats each time bin as one symbol, so with 20 bins it would parse only 20 symbols per response; we did not evaluate it here.

The measures studied here are not the clinical PCI, and we make no claim about published clinical results. Clinical PCI is computed from source-modeled, TMS-evoked EEG with many more time samples, a statistical binarization and its own normalization [2], and its later variant $PCI_{ST}$ [43] does not use LZ compression of a source-by-time matrix. Whether comparable ordering effects occur in clinical recordings, which differ in length, sparsity and source correlations, remains untested.

## 4.1. Limitations

Apart from the check in recorded responses (Section 2.14), all results come from simulated leaky integrate-and-fire networks with sparse directed connectivity, a single perturbation protocol and 100 to 3000 neurons; we tested denser connectivity at one size only. The responses were short and sparse, the regime in which ties are most common. The empirical check used one public data set of spike-sorted mouse units rather than source-modeled TMS-EEG, and its interval could not exclude practically meaningful changes. We calibrated background input per family and size, so differences in drive may explain the residual differences under relabeling. The synthetic benchmark used simplified generators at the densities and length of our responses, so its sensitivity profile may not transfer to other data. The order effects are direct evidence that the arrangement of a response changes its score, because reordering changes nothing else, but the evidence that adjacent co-activation accounts for their size is associative. Monte Carlo error remained above the 0.10 target for many statistics, notably in the bin-width analyses and at $k_{out} = 10$; where we had specified a precision extension, the pre-specified readings were unchanged, although some individual significance counts near the threshold changed. We applied the published implementations to our matrices rather than to the data for which they were designed, with one NumPy version and two processor settings.

## 4.2. Conclusion

Lempel–Ziv-based complexity computed from a flattened neuron-by-time matrix depends on the order in which neurons are read. In our simulated networks, index order produced a topology effect and a rewiring trend that did not survive random relabeling under the pre-specified criteria; the effects were associated with neuron numbering that placed co-active network neighbors next to each other. Sorting rows by activity did not guarantee independence from the labels when many rows were tied, and label-free orders differed in which kinds of structure they detected. Studies that use these measures should report the row order and tie rule, check key comparisons under random relabeling, and choose the order according to what they aim to detect.

## Data and Code Availability

The simulation and analysis code, including a runnable implementation of steps 2–4 of the order check, is available at https://github.com/farbod-bigdeli/lz-neuron-order and archived at https://doi.org/10.5281/zenodo.25134217. We archived the saved spike times and derived tables at https://doi.org/10.5281/zenodo.25134282. The mouse recordings analyzed in Section 2.14 are available from the DANDI Archive (Dandiset 000458, version 0.230317.0039, CC BY 4.0) [37], and the code release includes the scripts for their analysis. We do not redistribute the two published implementations. Instead, the repository includes a script that downloads them at PCIcalc commit c16c9d3 and the updated example’s commit cdf1948 and checks them against the pinned versions.

Our code applies the two compatibility patches described in the Supplementary Methods at run time.

## Supplementary Material

Supplementary Methods, Supplementary Note S1 (the parse of the original PCI and its dependence on source order) and Supplementary Note S2 (the analysis of recorded responses). Supplementary Figures S1–S5: WS–BA contrast; paired stimulated and sham runs; dependence on processor settings; surrogate types in the network responses; row order in recorded responses. Supplementary Tables S1–S8: background-input weights; deviation log; Monte Carlo error; family tests under random relabeling; bin width; $k_{out} = 10$; tests in recorded responses; per-mouse values in recorded responses. Supplementary Specification: the written analysis plan with its deviations.

## CRediT authorship contribution statement

Farbod Bigdeli: Conceptualization, Methodology, Software, Validation, Formal analysis, Investigation, Data curation, Visualization, Writing – original draft, Writing – review and editing. Ishfaq Ahmad: Supervision, Writing – review and editing.

## Funding

This research did not receive any specific grant from funding agencies in the public, commercial, or not-for-profit sectors.

## Declaration of competing interest

The authors declare that they have no known competing financial interests or personal relationships that could have appeared to influence the work reported in this paper.

## Declaration of generative AI and AI-assisted technologies in the manuscript preparation process

During the preparation of this work the authors used Claude (Anthropic) and ChatGPT (OpenAI) to edit the language and structure of the manuscript and to help write and check analysis and plotting code. After using these tools, the authors reviewed and edited the content as needed and take full responsibility for the content of the published article.